\documentclass[11pt,letterpaper]{article}
\usepackage[T1]{fontenc}
\usepackage[utf8]{inputenc}
\usepackage{lmodern,microtype}
\usepackage[margin=1in,headheight=14pt]{geometry}
\usepackage{booktabs,multirow,amsmath,amssymb,array,tabularx}
\usepackage{graphicx,authblk,xurl,needspace,placeins}
\usepackage[font=small,labelfont=bf]{caption}
\usepackage[numbers,sort&compress]{natbib}
\usepackage[hidelinks,pdfencoding=auto]{hyperref}
\hypersetup{
  pdftitle={From Digital Library Records to Trust-Grounded Virtual Experts for Knowledge Retention},
  pdfauthor={James Ecker; Jian Wu; B. Danette Allen; Michael L. Nelson},
  pdfsubject={Expanded version of the JCDL 2026 paper},
  pdfkeywords={ALICE, knowledge retention, digital libraries, virtual experts, knowledge graphs},
  pdflang={en-US}
}
\newif\ifanonymous
\anonymousfalse
\newcommand{\sysname}{ALICE}
\newcommand{\sysnameintro}{ALICE (AI Leveraged Information Capture and Exploration)}
\newcommand{\veA}{VirtualD}
\newcommand{\veB}{VirtualN}
\newcommand{\veAshort}{VD}
\newcommand{\veBshort}{VN}
\newcommand{\gptoss}{\texttt{gpt-\allowbreak oss-\allowbreak 20b}}
\newcommand{\gptosslatest}{\texttt{gpt-\allowbreak oss:\allowbreak latest}}
\newcommand{\claudemodel}{\texttt{claude-\allowbreak sonnet-\allowbreak 4-\allowbreak 6}}
\newcommand{\geminimodel}{\texttt{gemini-\allowbreak 2.5-\allowbreak flash}}
\newcommand{\codedavinci}{\texttt{code-\allowbreak davinci-\allowbreak 002}}
\providecommand{\Description}[1]{}

\title{From Digital Library Records to Trust-Grounded Virtual Experts for Knowledge Retention}
\author[1]{James Ecker}
\author[1]{Jian Wu}
\author[2]{B. Danette Allen}
\author[1]{Michael L. Nelson}
\affil[1]{Old Dominion University, Norfolk, Virginia, USA}
\affil[2]{NASA Langley Research Center (Emeritus), Hampton, Virginia, USA}
\date{Expanded version --- October 27, 2026}

\begin{document}
\maketitle
\begin{center}
\footnotesize
\href{mailto:jecke004@odu.edu}{jecke004@odu.edu}\quad
\href{mailto:jwu@cs.odu.edu}{jwu@cs.odu.edu}\quad
\href{mailto:bdallen@odu.edu}{bdallen@odu.edu}\quad
\href{mailto:mln@cs.odu.edu}{mln@cs.odu.edu}
\end{center}

\begin{abstract}
Long-lived technical organizations depend on senior subject matter experts whose knowledge is only partially preserved in reports, publications, and archival metadata. Digital libraries preserve those records, but they rarely provide centralized, expert-scoped, question-answering access to the knowledge of people who leave or change roles. We present an implemented knowledge-retention prototype, built on \sysname{}, an architecture for large language model (LLM)--knowledge-graph interaction and grounded evidence provenance, that creates virtual experts from digital-library records. Its core contribution is a data-organization layer for expert-scoped knowledge: author-scoped ingestion from the NASA Technical Reports Server (NTRS), Docling-derived chunking, evidence-aligned triple extraction into per-expert Kuzu graphs, and a lifecycle model for creating, refreshing, and retiring expert knowledge bases; a trust-aware, persona-conditioned conversational interface is one application built on that layer. We also introduce Trust-Propagated Path Retrieval (TPPR), a graph retrieval mechanism that scores multi-hop evidence chains by the geometric mean of their edge certainty scores. On standard multihop question answering (QA) benchmarks, the \sysname{} retrieval architecture with GPT-4o achieves 56.5\% exact match (EM) with TPPR on 2WikiMultihopQA and 32.5\% EM with high-recall retrieval on MuSiQue. Oracle analysis indicates that MuSiQue is limited primarily by retrieval coverage, with a 37.5\% retrieval failure rate versus 8.5\% for 2WikiMultihopQA. The analysis snapshot includes two expert collections spanning 74 publications, 5,866 chunks, 25,534 entities, and 22,734 extracted relations. A formative masked pilot with 10 \ifanonymous\else NASA \fi domain experts suggests that virtual-expert responses are rated substantially more human-like than baseline LLM responses and can be identified above chance, while remaining too small for inferential claims.
\end{abstract}


\medskip

\section{Introduction}

Digital libraries preserve the documentary record of research, but not the interactive, question-answering access organizations rely on when senior experts leave or change roles. NASA reported that approximately 3,870 employees accepted 2025 separation programs and projected a remaining civil-service workforce of about 14,000, a reduction exceeding 20\%~\cite{thehill2025nasacuts,nasawatch2025resignations,wall2025nasa}. In 2026, the agency began recruiting to rebuild core competencies and support lunar goals~\cite{leinfelder2026nasahiring,cowing2026competencies,asch2026nasahiring}. This contraction-and-rebuilding cycle heightens the need for durable institutional memory: the problem is not absent documents but records scattered across repository interfaces, impeding expert-scoped questions about collaboration, methodological evolution, and documented design decisions.

This paper describes an implemented virtual-expert knowledge-retention prototype built on \sysnameintro{}. \sysname{} provides the large language model (LLM)--knowledge-graph interaction layer and grounded evidence provenance; the surrounding service handles acquisition from the NASA Technical Reports Server (NTRS)~\cite{ntrs, 10.1108/10662249510094768}, per-expert lifecycle and storage, and user-facing chat. Each expert is built from author-scoped retrieval over NTRS, converted into chunks with Docling, transformed into a property graph in Kuzu, indexed for dense retrieval, and exposed through a chat interface that can switch among separate expert knowledge bases at runtime.

Per-expert isolation reduces cross-expert contamination, span-level provenance makes support inspectable, and trust-aware retrieval supports more defensible answers to expert-specific questions.

Our contributions are:
\begin{enumerate}
  \item An author-scoped workflow that extracts records from a digital library into separate expert knowledge bases, each with its own graph, embeddings, metadata, and conversational persona.
  \item An evidence-aligned extraction pipeline that stores supporting spans and computes ingest confidence from evidence alignment, entity anchoring, evidence scope, and raw model confidence.
  \item A trust-scored retrieval layer that combines ingest confidence, query-conditioned relevance, provenance, and optional LLM grounding before prompt construction.
  \item \textbf{Trust-Propagated Path Retrieval (TPPR)}, a novel mechanism that enumerates 1- and 2-hop knowledge graph (KG) paths anchored to question entities and selects context by the geometric mean of per-edge certainty scores, favoring evidence well-grounded at every step of a chain.
  \item An evaluation-ready system design that includes both offline benchmark scripts and a masked human-evaluation workbench for virtual-expert assessment.
\end{enumerate}

We regard the data foundation---contributions (1) and (2)---as the lasting contribution of this work: the persona-conditioned interface is one application built on it, and Section~\ref{sec:discussion} examines its design choices, including what author attribution can scope and when per-expert isolation helps or hurts.

\section{Related Work}

Knowledge-management research has long distinguished between document preservation and usable organizational knowledge~\cite{dalkir2017knowledge}. In practice, expert knowledge retention often fails because relevant artifacts are distributed across publications, reports, informal context, and personal communication, making them difficult to recover in response to specific questions.

Recent retention systems make this problem concrete. Expert Mind combines interviews, think-aloud sessions, corpus ingestion, vector storage, and chat for energy-sector knowledge preservation~\cite{cervera2026expertmind}; CHOIR supports document-grounded organizational memory in research labs~\cite{lee2026choir}; and VReadPro integrates retrieval-augmented generation (RAG) dialogue with digital-library catalogs~\cite{li2025vreadpro}. The first two center elicited interviews or live communication, while VReadPro targets reading promotion. Our prototype instead transforms archival technical records into expert-specific, inspectable knowledge bases.

A complementary line of work simulates specific individuals directly. Park et al.\ ground generative agents in two-hour qualitative interviews with more than 1,000 people and show that the resulting agents reproduce their subjects' survey responses and behaviors with high fidelity~\cite{park2024simulations}. Character-LLM goes further and edits a specific person's biographical experiences into model weights, so that the model itself performs the role~\cite{shao2023characterllm}. Both target behavioral and stylistic fidelity, and neither exposes the evidentiary basis of what the simulated person says. Our virtual experts are bounded by the archival record of a person's published work, every claim is grounded in retrievable span-level evidence, and persona conditioning affects style rather than content.

Digital libraries provide the archival substrate. NTRS exposes bibliographic metadata and NASA full text, but as an institutional repository it characterizes the historical output of the agency as a whole rather than the perspectives of individual researchers, and keyword search does not centralize expert-scoped Q\&A or relation paths. Recent work preserves publication context~\cite{kroll2022narrative}, extracts scholarly concepts~\cite{ateia2025tpdl}, converts text into LLM-enriched graphs~\cite{nandini2025organising}, supports provenance-aware document/KG Q\&A~\cite{sapidis2025provenance}, selects evidence for reliable scholarly Q\&A~\cite{pati2025kspan}, and exposes research-KG quality for human curation~\cite{john2025scikgdash}. Our prototype combines these directions, creating separate expert knowledge bases from repository metadata while \sysname{} retains span-level evidence per relation.

Recent RAG systems address part of this problem by grounding generation in external corpora~\cite{lewis2020rag,gao2023ragsurvey}. Graph-augmented variants have proliferated: GraphRAG performs community detection and hierarchical summarization over an extracted entity graph to answer global, corpus-level questions~\cite{edge2024graphrag}, while LightRAG highlights the value of lightweight entity and relation structure in retrieval pipelines~\cite{guo2024lightrag}; Peng et al.\ survey the rapidly growing design space~\cite{peng2024graphragsurvey}. A recent systematic comparison finds that graph-based retrieval is most beneficial on multi-hop questions~\cite{han2025ragvsgraphrag}---precisely the regime that expert-scoped knowledge retention inhabits. In parallel, knowledge-graph research has shown the value of explicit entity-relation representations for reasoning, discovery, and semantic search~\cite{ji2022kgsurvey}. None of these attach span-grounded evidence-confidence scores to individual relations; \sysname{} attaches an evidence-grounded certainty score to every edge.

Among graph RAG systems, HippoRAG~\cite{gutierrez2024hipporag} is the most closely related: it builds a knowledge graph from a document corpus and retrieves via Personalized PageRank over a graph without per-edge evidence-confidence scores. The \sysname{} architecture differs in that every edge carries an evidence-grounded certainty score, enabling retrieval-time trust filtering and TPPR path scoring. IRCoT~\cite{trivedi2022ircot} targets multi-step question answering (QA) through iterative retrieval with chain-of-thought, without a structured graph. We evaluate on MuSiQue~\cite{trivedi2022musique} and 2WikiMultihopQA~\cite{ho2020wikimultihop}, benchmarks both systems use, treating their published results as contextual rather than matched baselines because corpora and readers differ.

On the systems side, the prototype uses Docling for high-fidelity document conversion~\cite{auer2024docling} and Kuzu as an embedded graph database~\cite{kuzu2025docs}, a combination suited to local, controlled deployments over institutionally curated collections.

\section{System Overview}
\label{sec:system-overview}

\begin{figure}[htbp]
\centering
\includegraphics[width=\linewidth]{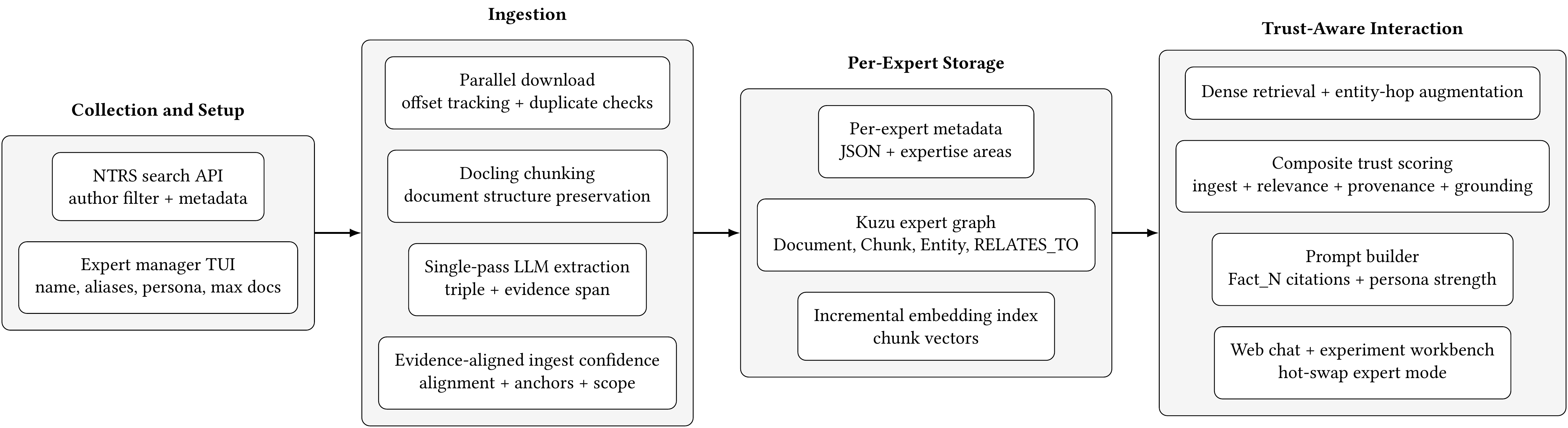}
\caption{\sysname{}-backed virtual-expert service architecture. The service creates each expert from author-scoped digital-library records and stores it in a separate graph and embedding index before exposing it through trust-aware conversational access.}
\Description{A four-stage architecture diagram showing collection and setup, ingestion, per-expert storage, and trust-aware interaction. NTRS search and an expert manager feed a download, chunking, extraction, and confidence pipeline, which then writes separate expert metadata, graph storage, and embeddings. Those feed retrieval, trust scoring, prompt construction, and web interfaces.}
\label{fig:architecture}
\end{figure}

Figure~\ref{fig:architecture} summarizes the \sysname{}-backed virtual-expert service. The central design choice is that each virtual expert is represented by its own knowledge base: a separate directory, graph database, embedding index, downloads cache, and metadata record. The service does not merely tag facts by expert inside one shared graph. This separation makes expert-scoped retrieval explicit and lets the interface switch from one expert to another without blending their evidence.

The technical challenge is not simply to add a chat interface on top of documents. A knowledge-retention system must preserve expert scope, turn static records into answerable structure, expose support for generated claims, and recover multi-step relationships that are easy to miss in repository search. Table~\ref{tab:technical-challenges} provides a technical-challenge mapping that relates those challenges to the concrete mechanisms detailed below. The companion project repository is available online~\cite{ecker2026aliceartifacts}.

\begin{table}[htbp]
\caption{Technical challenges and prototype design responses for knowledge-grounded virtual experts.}
\label{tab:technical-challenges}
\centering
\small
\renewcommand{\arraystretch}{1.1}
\begin{tabularx}{\linewidth}{@{}>{\raggedright\arraybackslash}p{0.23\linewidth}>{\raggedright\arraybackslash}p{0.30\linewidth}>{\raggedright\arraybackslash}X@{}}
\toprule
\textbf{Challenge} & \textbf{Why it matters for retention} & \textbf{Prototype response} \\
\midrule
Expert scoping from author-attributed records &
Users ask about a particular person's work, while digital-library records include aliases, coauthors, and overlapping collaborations. &
Author-scoped NTRS ingest, curator-managed aliases, and separate per-expert knowledge bases make expert boundaries explicit without asserting sole authorship. \\
\addlinespace[5pt]
Static documents to answerable knowledge &
Reports and papers preserve content, but not the relation structure needed for direct question answering. &
Docling-derived chunks are converted into evidence-aligned triples with provenance fields such as page, section, chunk ID, and \texttt{evidence\_text}. \\
\addlinespace[5pt]
Unsupported or cross-expert answers &
A useful virtual expert must answer from the selected expert's record and show why a claim is supported. &
Per-expert graph stores bound retrieval to the selected record; trust scoring and inline fact citations expose the available support. \\
\addlinespace[5pt]
Multi-hop expert questions &
Questions about collaborators, methods, programs, and lineage often require following more than one relation. &
TPPR retrieves 1- and 2-hop paths whose edges are weighted by evidence-aligned certainty, surfacing well-supported reasoning chains. \\
\bottomrule
\end{tabularx}
\end{table}

\begin{figure}[htbp]
\centering
\includegraphics[width=\linewidth]{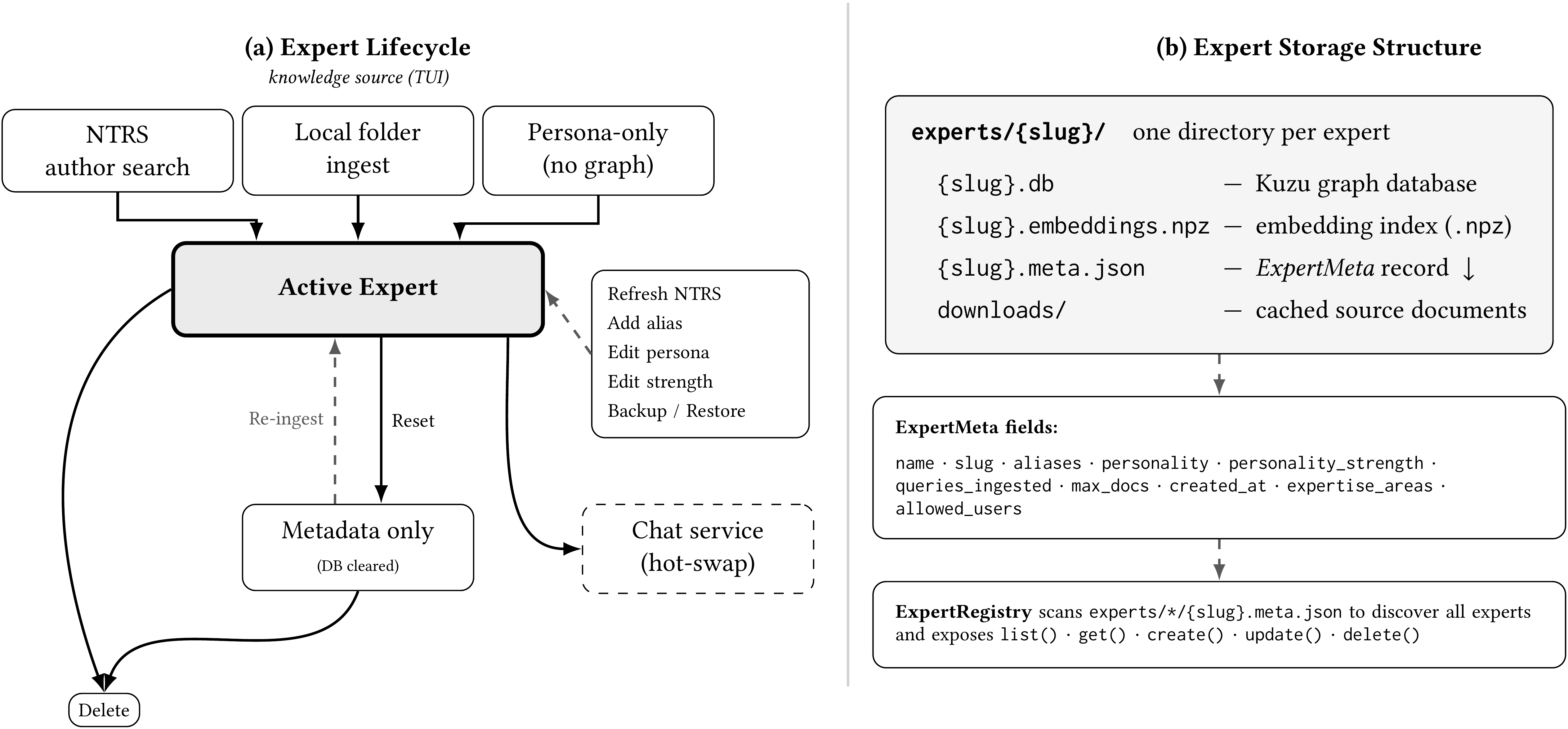}
\caption{Expert data model and lifecycle. \textbf{(a)}~Experts are created through an interactive terminal user interface (TUI) from one of three knowledge sources. Once active, the expert supports incremental refresh, alias ingestion under alternate author names, and persona editing, all scoped to that expert's separate stores. Reset clears the graph and embeddings while preserving the metadata record; delete removes the expert from the registry and removes its local store. Hot-swap activation in the chat service loads the selected expert stores and closes the old connection without a server restart. \textbf{(b)}~All of an expert's data lives in a single slug-named directory. The \texttt{ExpertMeta} JSON record holds all curatorial state. The \texttt{ExpertRegistry} discovers experts by scanning for those files, so every lifecycle operation is a local filesystem change with no shared state to coordinate.}
\Description{Two panels show an expert's lifecycle and storage. On the left, NTRS author search, local-folder ingestion, and persona-only creation lead to an active expert. Curatorial operations modify the expert; reset leaves metadata only, re-ingestion restores the knowledge base, deletion removes the expert, and hot-swap activation connects it to chat. On the right, one expert directory contains its graph, embedding index, metadata, and cached documents. The metadata lists curatorial fields, and the registry discovers experts by scanning their metadata files.}
\label{fig:expert-lifecycle}
\end{figure}

\subsection{Expert Data Model and Lifecycle}

Each virtual expert is represented by an \texttt{ExpertMeta} record whose primary key is a URL-safe \textit{slug} derived from the expert's full name. The slug names the expert's storage directory and is the identifier used throughout the system by the registry, ingestion pipeline, retriever, and chat API. Alongside the slug, the metadata record stores the expert's display name, a free-text persona description, a persona strength value in $[0,1]$, a list of NTRS query strings that have been run for this expert, a document cap, a creation timestamp, an auto-computed list of expertise areas, and an optional access-control list of permitted user emails (an empty list means the expert is accessible to all participants of the deployment).

Expert creation is handled by an interactive terminal user interface (TUI) used by a curator or system maintainer. The TUI prompts for name, persona, access controls, and knowledge source. Three source modes are supported. \emph{NTRS author search} queries the NTRS API using the author name parameter and downloads matching publications up to a configurable document cap. \emph{Local folder ingest} accepts PDF, DOCX, PPTX, HTML, Markdown, and spreadsheet files, with optional LLM-assisted metadata inference for documents that lack title or author fields. \emph{Persona-only} mode creates an expert record with no knowledge graph for cases where conversational persona injection alone is sufficient. Once created, an expert can be refreshed at any time; a persistent per-query offset means re-running NTRS ingest picks up only publications added since the previous run.

A key mechanism for author disambiguation---a problem studied extensively in the digital-library literature~\cite{smalheiser2009author,ferreira2012survey}---is the alias system. Scientific authors frequently publish under multiple name variants---initials, married names, transliterated spellings---that would not all match a single NTRS query. NASA does not mandate ORCID registration, so NTRS records cannot be reliably scoped by persistent identifier; curator-managed aliases fill that gap. The alias operation lets the curator run additional NTRS searches under alternate name strings and merge the results into the same expert's graph; each query joins \texttt{queries\_ingested} and each canonical name joins \texttt{aliases}, keeping ingestion history auditable. Because scoping is by author-attributed publication rather than sole authorship, a coauthored document may appear in multiple expert knowledge bases.

Expertise areas are computed automatically after ingest from each citation's NTRS \texttt{subjectCategories} field---no LLM call required---and surfaced in the chat interface so users see the expert's domain coverage before asking questions. Like the knowledge base itself, they are temporally bounded by the ingested publications: a virtual expert reflects what its subject had published as of ingestion.

The storage layout maps directly onto these semantics: each expert's data lives beneath a slug-named subdirectory holding the Kuzu database, compressed embedding index, downloads cache, and metadata JSON. The \texttt{ExpertRegistry} discovers experts by scanning for metadata files, so adding, removing, or resetting an expert is a local filesystem operation with no shared state. The chat service uses the registry to hot-swap the active knowledge base at runtime, loading the new stores and atomically swapping retriever and prompt state before closing the previous connection. Figure~\ref{fig:expert-lifecycle} summarizes the lifecycle and storage layout.

\subsection{Author-Scoped Ingestion}

Ingestion from NTRS into \sysname{} uses the API's dedicated \texttt{author} parameter rather than keyword search, limiting each run to publications attributed to the target individual without implying that all content is uniquely theirs. A persistent offset per query enables incremental harvesting. Duplicate checks use both citation URLs and content hashes, preventing re-ingest even when URLs change.

Documents are downloaded in parallel and chunked with Docling. Each structured chunk stores \texttt{content}, \texttt{section\_heading}, \texttt{page\_number}, and document provenance, which the interface exposes as citation context. Embeddings also update incrementally: only previously unseen chunk identifiers are embedded during refresh.

\subsection{Evidence-Aligned Triple Extraction}

\sysname{} performs relation extraction in a single LLM call per chunk, folding named entity recognition (NER)~\cite{li2022nersurvey} and relation classification into one generation step. For each extracted triple, the model returns subject and object strings and types, a relation phrase, a raw certainty score, and a minimal \texttt{evidence\_text} quote. The extraction model is configurable; the models and inference settings used for the reported expert collections and benchmarks are detailed in Section~\ref{sec:model-config}. The \sysname{} layer rejects unsupported or weakly anchored triples before storage by computing an evidence-aligned ingest confidence score.

Let $a$ denote evidence-alignment quality, $n$ entity-anchor quality, $s$ evidence-scope quality, and $c_{\mathrm{raw}}$ the clipped raw certainty reported by the model. The ingest confidence stored on each relation is:
\begin{equation}
\label{eq:ingest}
C_{\mathrm{ingest}} = 0.45a + 0.25n + 0.20s + 0.10c_{\mathrm{raw}}.
\end{equation}

The coefficients in Equation~\ref{eq:ingest} are heuristic configuration defaults rather than learned calibration parameters; empirical calibration and a sensitivity characterization of these coefficients are planned as part of the full evaluation (Section~\ref{sec:futurework}). Alignment is scored by exact span matching, normalized matching, or sentence-level fallback; entity anchoring verifies that the subject and object are present in the evidence or its covering sentence; scope penalizes long or hedged evidence strings. Triples with \path{entity_anchor_score} below 0.75 are rejected. Each relation stores \path{certainty_score}, \path{raw_certainty_score}, \path{evidence_text} with character offsets, the three component scores, and \path{confidence_version}.

\subsection{Graph Representation}

\begin{figure}[htbp]
\centering
\includegraphics[width=\linewidth]{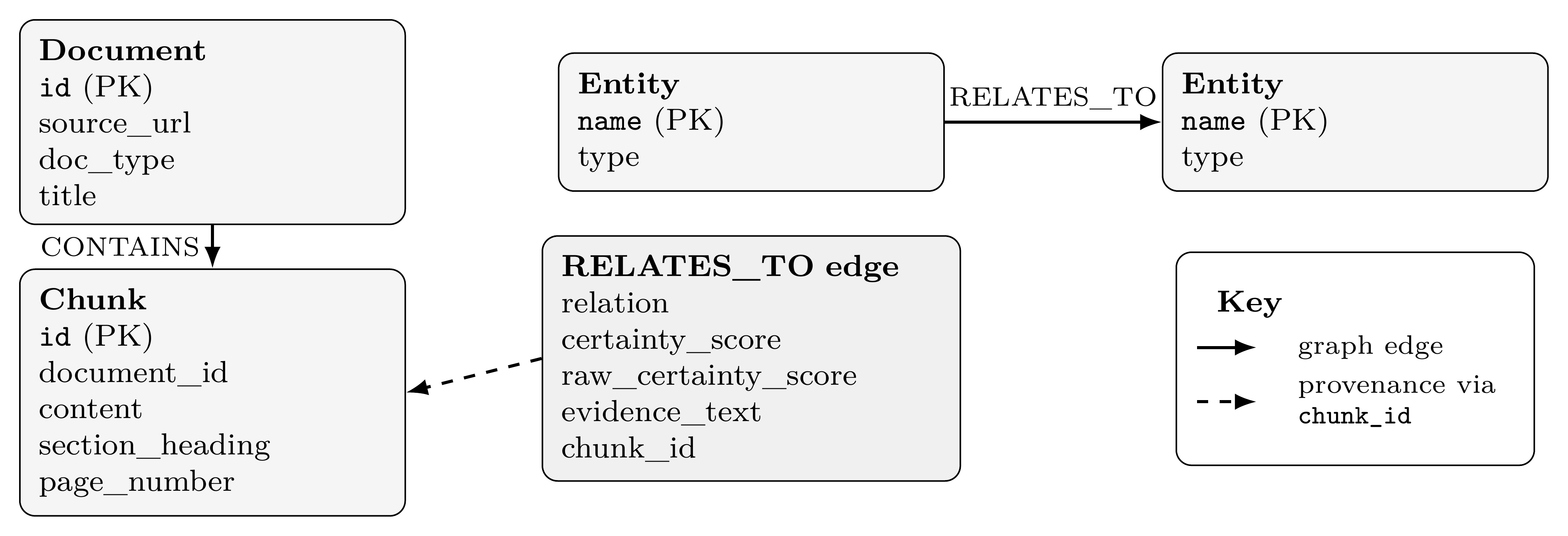}
\caption{Core Kuzu schema for one expert graph. Documents contain chunks; entity-to-entity relations store both semantic content and evidence-aligned confidence fields, with \texttt{chunk\_id} linking each relation back to its supporting chunk.}
\Description{A compact schema diagram with Document and Chunk nodes on the left and two Entity nodes on the right. A CONTAINS edge connects Document to Chunk. A RELATES_TO edge connects one Entity to another. A relation-properties box lists relation, certainty score, raw certainty score, evidence text, and chunk id, and a dashed line points from that box to the Chunk node to show provenance. A small key explains that solid arrows are graph edges and the dashed arrow is a provenance link via chunk id.}
\label{fig:expert-schema}
\end{figure}

Each expert graph is stored in Kuzu as a property graph with node tables for documents, chunks, entities, and ingest state, and relationship tables for document containment and entity relations. Figure~\ref{fig:expert-schema} presents the core expert-graph schema; the auxiliary \texttt{IngestState} table is omitted for readability. A typical anonymized relation record has subject \texttt{occupancy grid}, relation \texttt{obtained from}, object \texttt{LIDAR measurements}, \texttt{certainty\_score = 1.0}, and \texttt{evidence\_text} ``Such an occupancy grid can be obtained for example from LIDAR measurements.'' This schema makes retrieval and trust estimation operations over explicit, inspectable graph records instead of opaque prompt context.

\FloatBarrier
\section{Trust-Scored Retrieval and Generation}

Grounded expert responses require more than semantically similar passages: \sysname{} must recover connected evidence, distinguish strong support from weak associations, and carry that provenance into the final answer. The following pipeline addresses those requirements.

\subsection{Graph-Augmented Dense Retrieval}

At query time, the retriever first embeds the user question and retrieves the top-$k$ chunks from the expert's embedding index. It then augments those results with graph-connected chunks whose triples involve entities explicitly or approximately mentioned in the query. The implementation supports one-hop and bounded two-hop expansion, which is useful for questions that name a person, program, or organization but require nearby relation context that is not in the initial dense-retrieval set.

The stage is intentionally asymmetric: embeddings provide semantic recall, graph augmentation injects relation-bearing chunks for expert-specific questions such as coauthorship or topic lineage, and the merged set becomes the candidate context for trust scoring.

\subsection{Trust-Propagated Path Retrieval}
\label{sec:tppr}

Dense retrieval and one-hop entity augmentation recover many relevant chunks, but multihop questions that require following a relationship chain can be missed when no single intermediate entity is prominent in the query. To address this, we introduce Trust-Propagated Path Retrieval (TPPR).

\emph{Entity anchoring.} Query entities are anchored by string matching, not a learned NER model: question spans are compared against stored \texttt{Entity.name} values using exact and normalized (case- and punctuation-folded) matching, with approximate mentions admitted by the same matching used for entity-hop augmentation. This keeps anchoring deterministic and inspectable but shares the alias limitation of the entity-match boost (Section~\ref{sec:trust}): unmatched name variants are simply not anchored, and no paths are enumerated from them. Entity-level alias resolution would address both at once and is future work.

TPPR enumerates 1- and 2-hop paths from query-anchored entities in the knowledge graph using Cypher queries against the Kuzu database. For a path $\pi = (e_1, r_1, e_2, r_2, \ldots, r_h, e_{h+1})$ of length $h$, the path trust score is:
\begin{equation}
\label{eq:pathtrust}
\mathrm{PathTrust}(\pi) = \left(\prod_{i=1}^{h} c_i\right)^{1/h},
\end{equation}
where $c_i$ is the ingest certainty score of the $i$-th edge relation. The geometric mean penalizes chains containing weakly evidenced links. TPPR ranks one-hop and two-hop paths separately by $\mathrm{PathTrust}$, selects the top-25 paths from each hop depth (50 total), and unions those paths' chunk IDs into the candidate context set. Maintaining equal per-depth budgets prevents deep paths from crowding out shallow ones when the graph is dense.

A path drawn from one of the expert graphs makes the mechanism concrete: \texttt{CPHS} (cyber-physical-human systems) $\rightarrow$ (\texttt{built into}, $c{=}1.00$) $\rightarrow$ \texttt{\ifanonymous\else ATTRACTOR\fi} $\rightarrow$ (\texttt{aimed at building a basis for certification}, $c{=}0.87$) $\rightarrow$ \texttt{classes of autonomous cyber-\allowbreak physical-\allowbreak human systems}, giving $\mathrm{PathTrust} = (1.00 \times 0.87)^{1/2} = 0.93$. A question like ``how does this expert's work connect cyber-physical-human systems to certification?'' names the endpoints but not the intermediate program, so no single chunk ranks highly under dense retrieval; TPPR surfaces the two chunks evidencing each hop, each with its own citation and span. The geometric mean is what makes this ranking evidence-sensitive rather than merely structural. A chain with edge certainties $(1.0, 0.6)$ scores $0.77$ and ranks below a uniformly supported chain at $(0.8, 0.8)$, which scores $0.80$, even though the two have identical arithmetic means: relative to an arithmetic average, the geometric mean penalizes imbalance, so a weakly evidenced link depresses the score of the entire chain. It is not a strict minimum operator---a sufficiently strong link can partially offset a weaker one---but uniformly supported chains are preferred over unevenly supported ones at equal average certainty. This imbalance-penalizing behavior is the property the inference-question gains in Table~\ref{tab:wiki} reflect---inference questions are answered correctly only when every hop of the chain is well evidenced, not merely present in the graph.

This differs from Personalized PageRank (used in HippoRAG) in two key ways. First, TPPR selects \emph{specific} paths rather than diffusing probability mass globally. Second, path selection is driven by per-edge evidence quality rather than graph structure: a well-traveled relation with weak evidence ranks below a sparse relation with strong evidence. Both properties arise naturally from \sysname{}'s evidence-aligned ingest pipeline.

\subsection{Composite Trust Scoring}
\label{sec:trust}

The system scores each retrieved triple with a \texttt{TrustBundle} containing four signals: ingest confidence, query-conditioned relevance, provenance count, and optional grounding score. Query-conditioned relevance is the cosine similarity between the query embedding and an embedding of the triple text. Provenance is derived from the number of independently extracted matching relations elsewhere in the graph. Grounding, when enabled, asks an LLM whether the source chunk actually supports the triple as a claim. Table~\ref{tab:trust-signals} summarizes these signals and their default weights.

\begin{table}[htbp]
\caption{Default trust signals in the \sysname{} evaluation configuration. Weights are heuristic configuration defaults. Grounding is implemented but was disabled in the reported runs; it adds one LLM verification step per triple.}
\label{tab:trust-signals}
\centering
\small
\begin{tabularx}{\linewidth}{@{}l>{\raggedright\arraybackslash}Xr@{}}
\toprule
\textbf{Signal} & \textbf{Purpose} & \textbf{Weight} \\
\midrule
Ingest confidence & Extraction quality and evidence fit & 0.4 \\
Query relevance & Query-conditional triple alignment & 0.4 \\
Provenance & Cross-chunk corroboration & 0.2 \\
Grounding & LLM entailment check on source chunk & 0.0 \\
\bottomrule
\end{tabularx}
\end{table}

For a triple $\tau$ and query $q$, the composite trust score is:
\begin{equation}
\label{eq:trust}
T(q,\tau) = \frac{\sum_{s \in \mathcal{S}(\tau)} w_s f_s(q,\tau)}{\sum_{s \in \mathcal{S}(\tau)} w_s},
\end{equation}
where $\mathcal{S}(\tau)$ is the set of signals available for $\tau$. In the default configuration, the heuristic weights are 0.4 for ingest confidence, 0.4 for query relevance, 0.2 for provenance, and 0.0 for grounding unless the expensive grounding pass is explicitly enabled. These weights are treated as system parameters rather than calibrated probabilities; as with Equation~\ref{eq:ingest}, empirical calibration and sensitivity analysis of the weight configuration are planned for the full evaluation (Section~\ref{sec:futurework}).

Grounding is disabled by default in the deployment and in every reported run: it adds one LLM verification call per candidate triple, a cost that scales with retrieval breadth and is hard to justify at interactive latencies. Characterizing its accuracy--cost trade-off is part of the planned full evaluation (Section~\ref{sec:futurework}).

Any triple whose subject or object appears verbatim in the query receives a flat 0.20 entity-match boost (clamped at 1.0). Verbatim matching does not resolve aliases or historical renames (\emph{Lewis} vs.\ \emph{Glenn Research Center}); aliased entities simply miss the boost, and entity-level alias resolution is future work.

After scoring, the retriever performs two trust-aware normalization steps. First, identical $(subject, relation, object)$ triples are deduplicated by keeping the highest-scoring instance. Second, chunks are ordered in two tiers: embedding-retrieved chunks retain their dense-retrieval rank, while entity-augmented chunks follow, ordered by their best triple trust score. This preserves the dense-retrieval anchor while using trust to prioritize the graph-derived context that follows it.

\subsection{Prompts, Citations, and Persona}

The prompt builder converts retrieved chunks and scored triples into a structured prompt that includes source excerpts and short-ID graph facts (e.g., \texttt{Fact\_3a4f2b}), where each ID is a 6-character hex prefix derived from the triple's stable fact identifier. The response model is instructed to place each fact citation inline, immediately after the sentence it supports, rather than collecting citations at the end of a paragraph. This is an important interaction detail for knowledge-retention use cases because users need to see exactly which claim came from which retrieved fact.

Expert interaction is persona-conditioned but bounded. Each expert can store a persona description and a \texttt{personality\_strength} value in $[0,1]$. The system uses that value to determine how strongly the persona is injected into the system prompt and whether a per-query reminder is added at generation time. The persona controls response style; the expert-specific knowledge base controls retrieved evidence.

\subsection{Interface Support for Inspection}

The chat interface exposes the full citation structure of the generated answer. Each cited chunk can display the source title, NTRS URL, page number, section heading, and all cited triples associated with that chunk. The interface also renders per-signal trust bars for composite trust, ingest confidence, relevance, optional grounding, and provenance. This makes the system suitable not only for answering questions but also for auditing how and why an answer was formed.

\section{Implementation and Evaluation}
\label{sec:evaldesign}

Digital-library evaluation spans collection, system, user, and usage dimensions~\cite{fuhr2007evaluation}; ours accordingly combines collection-level characterization and offline benchmarks with a masked study of user interaction. This section declares the collections, framework, and model configuration before any result is reported.

\subsection{Expert Snapshot}

Table~\ref{tab:snapshot} reports the expert collections analyzed at draft time. These values were computed directly from the expert databases and metadata used for the analysis snapshot; the two collections were built through NTRS author search and expert-curated local-folder ingest respectively (both modes of Section~\ref{sec:system-overview}).

\begin{table}[htbp]
\caption{Expert collections in the analysis snapshot.}
\label{tab:snapshot}
\centering
\small
\begin{tabular}{lrrrrr}
\toprule
\textbf{Expert} & \textbf{Docs} & \textbf{Chunks} & \textbf{Ent.} & \textbf{Rel.} & \textbf{Persona} \\
\midrule
\ifanonymous\else B. Danette Allen \fi & 27 & 1,357 & 6,214 & 5,260 & 1.0 \\
\ifanonymous\else Natalia Alexandrov \fi & 47 & 4,509 & 19,320 & 17,474 & 1.0 \\
\midrule
Total & 74 & 5,866 & 25,534 & 22,734 & -- \\
\bottomrule
\end{tabular}
\end{table}

The snapshot highlights two properties: retention is implemented as multiple expert collections rather than one unified graph, and persona control is part of the data model rather than an interface afterthought.

\subsection{Model and Inference Configuration}
\label{sec:model-config}

All result-bearing model calls were made during June--July 2026. The expert graphs, virtual-expert responses, and generic human-study baseline used OpenAI \gptoss{}~\cite{openai2025gptoss}, served locally through Ollama's \gptosslatest{} MXFP4 build pulled June~3, 2026. Benchmark extraction used \path{mlx-community/Qwen2.5-14B-Instruct-4bit}; local answer ablations used the corresponding 14B, 32B, and 72B instruction-tuned 4-bit models~\cite{qwen2024qwen25}.

Hosted benchmark answers, the GPT extraction ablation, and the RAGTruth judge used the OpenAI API identifier \texttt{gpt-4o}~\cite{openai2024gpt4o}; this provider alias was not snapshot-pinned, and the retained logs contain no more specific model version. Human-study baselines used \texttt{gpt-4o}, Anthropic \claudemodel{}~\cite{anthropic2026sonnet46}, and Google \geminimodel{}~\cite{google2025gemini25flash}.

Answer calls were capped at 2,048 output tokens and extraction at 4,096; no temperature or generation seed was passed, so backend defaults applied. All non-expert human-study baselines received the same zero-shot instruction and question without retrieval context. The RAGTruth judge used an 8-token verdict, with context and answer truncated to 3,000 and 1,500 characters. Optional LLM metadata inference and retrieval-time grounding were disabled for the reported runs.

\subsection{Evaluation Framework}
\label{sec:eval-framework}

We evaluate the retrieval architecture through a framework that separates coverage, answer accuracy, profile ablations, missing-context behavior, present-context faithfulness, and human judgments. Table~\ref{tab:eval-framework} consolidates the task, data, metric, and evaluator for each component. The offline benchmark runs use MuSiQue~\cite{trivedi2022musique}, 2WikiMultihopQA~\cite{ho2020wikimultihop}, and HotpotQA distractor~\cite{yang2018hotpotqa}; each run ingests the question's provided context paragraphs into an on-the-fly knowledge graph, mirroring expert-service operation on a bounded document collection rather than a full open-web retrieval corpus.

\begin{table}[htbp]
\caption{Evaluation framework. Each row defines the task, data, metric, and evaluator before results are reported.}
\label{tab:eval-framework}
\centering
\small
\begin{tabular}{@{}>{\raggedright\arraybackslash}p{0.20\linewidth}>{\raggedright\arraybackslash}p{0.30\linewidth}>{\raggedright\arraybackslash}p{0.22\linewidth}>{\raggedright\arraybackslash}p{0.20\linewidth}@{}}
\toprule
\textbf{Task} & \textbf{Benchmark / data} & \textbf{Metric} & \textbf{Evaluator} \\
\midrule
Retrieval coverage and oracle analysis &
MuSiQue, 2WikiMultihopQA, and HotpotQA distractor contexts ($n=200$ each) &
Context ceiling, retrieval ceiling, retrieval failure rate &
String match of gold answer against provided and retrieved context \\
\addlinespace[2pt]
Benchmark QA accuracy &
MuSiQue answerable subset and 2WikiMultihopQA; HotpotQA contributes coverage and robustness settings &
Exact match (EM) under standard QA normalization &
Automatic comparison with gold answers \\
\addlinespace[2pt]
TPPR/profile ablations and model interaction &
Retrieval profiles in Table~\ref{tab:profiles} across local Qwen2.5 sizes and \texttt{gpt-4o} &
EM differences by profile, model, and question type &
Same gold-answer evaluator as QA accuracy \\
\addlinespace[2pt]
Missing-context hallucination &
HotpotQA distractor-only setting with gold supporting articles removed ($n=100$) &
Hallucination, acknowledgment, and correct-answer rates &
Warning-sentinel detection plus EM against gold answers \\
\addlinespace[2pt]
Present-context faithfulness &
RAGTruth QA examples with supplied context ingested into temporary graphs (100 deduplicated examples per profile) &
Unfaithful rate among non-acknowledged responses; acknowledgment rate &
\texttt{gpt-4o} LLM-as-judge, treated as an auxiliary signal \\
\addlinespace[2pt]
Masked virtual-expert pilot (formative; Section~\ref{sec:human_eval}) &
56 complete human-evaluation blocks from 10 \ifanonymous\else NASA \fi domain experts, six response sources per block &
1--5 accuracy/humanness ratings, identification accuracy, confidence &
Human raters under randomized response aliases \\
\bottomrule
\end{tabular}
\end{table}

We evaluate four retrieval profiles (Table~\ref{tab:profiles}) and report exact match (EM) for benchmark QA unless otherwise stated.

\begin{table}[htbp]
\caption{Retrieval profiles. All profiles use the same embedding + entity-hop retrieval base. \texttt{high\_recall} raises chunk recall; \texttt{trust\_filtered} removes facts below composite trust 0.6; \texttt{path\_trust} adds TPPR path chunks; \texttt{path\_trust\_filtered} combines TPPR with the 0.6 trust filter.}
\label{tab:profiles}
\centering
\small
\begin{tabular}{lcc}
\toprule
\textbf{Profile} & \textbf{TPPR} & \textbf{Trust filter ($\geq$0.6)} \\
\midrule
\texttt{high\_recall}         &              &              \\
\texttt{trust\_filtered}      &              & \checkmark   \\
\texttt{path\_trust}          & \checkmark   &              \\
\texttt{path\_trust\_filtered}& \checkmark   & \checkmark   \\
\bottomrule
\end{tabular}
\end{table}

\subsection{Offline Evaluation}

The repository includes an experiment workbench for automated benchmarking. The \texttt{experiments/} package supports both query-matrix runs across retrieval profiles and dataset-suite runs with gold answers. Both modes record runtime, retrieved chunks, retained facts, citations used, and summary trust statistics, allowing the evaluation framework in Table~\ref{tab:eval-framework} to be run without changing the serving code.

\subsection{Masked Evaluation Workbench}
\label{sec:workbench}

The prototype also includes a dedicated evaluation interface for human studies. The workbench can present live responses from virtual experts or compare them to static response banks. Participants rate answer quality and complete an identification task in which they guess which response came from which response source. Because the experiment service queries expert graphs without mutating the shared chat state, multiple expert-specific conditions can be evaluated under a common interface.

Factuality alone is not enough: a useful virtual expert must also cohere as an expert-specific system, so the identification task complements QA metrics by testing whether expert-specific behavior is perceptible. Results from a formative pilot run on this workbench are reported in Section~\ref{sec:human_eval} as exploratory rather than confirmatory evidence.

\FloatBarrier
\section{Retrieval Architecture Evaluation}
\label{sec:results}

This section reports results for the offline components of the framework in Table~\ref{tab:eval-framework}: oracle coverage, benchmark QA accuracy, profile ablations, and the two hallucination settings.

\subsection{Retrieval Oracle Analysis}

For the coverage task in Table~\ref{tab:eval-framework}, we measure whether the gold answer appears in the provided context paragraphs (context ceiling) and in \sysname{}'s retrieved chunks (retrieval ceiling). A question where the answer is retrieved but answered incorrectly is a \emph{reasoning failure}; one where the answer is in context but never retrieved is a \emph{retrieval failure}. All rates use the full 200-question sample; retrieval failure rate equals context ceiling minus retrieval ceiling. Table~\ref{tab:oracle} shows lower QA performance tracks retrieval failure more closely than hop depth: MuSiQue and 2WikiMultihopQA are both multihop, yet their retrieval failure rates differ by 29 points.

\begin{table}[htbp]
\caption{Oracle ceiling analysis ($n=200$ per dataset). Retrieval failures contain the answer in the provided context but not in retrieved chunks; all percentages use the full sample. Counts are exact.}
\label{tab:oracle}
\centering
\small
\begin{tabular}{lrrr}
\toprule
\textbf{Dataset} & \textbf{\shortstack{Context\\ceiling}} & \textbf{\shortstack{Retrieval\\ceiling}} & \textbf{\shortstack{Retrieval\\failures}} \\
\midrule
HotpotQA distractor  & 96.5\% & 94.0\% & 2.5\% \\
2WikiMultihopQA      & 92.5\% & 84.0\% & 8.5\% \\
MuSiQue              & 100.0\% & 62.5\% & \textbf{37.5\%} \\
\bottomrule
\end{tabular}
\end{table}

\subsection{Benchmark Results}

For the benchmark QA accuracy task in Table~\ref{tab:eval-framework}, Table~\ref{tab:musique} compares \sysname{} retrieval profiles on MuSiQue. With \texttt{gpt-4o} as the answering LLM (retrieval architecture unchanged), \texttt{high\_recall} reaches 32.5\% EM. For context, HippoRAG reports 19.2\% EM and 29.8\% F1 with GPT-3.5-turbo-1106~\cite{gutierrez2024hipporag}, while IRCoT reports 26.5\% EM and 36.5\% F1 with GPT-3 \codedavinci{}~\cite{trivedi2022ircot}. Those systems retrieve from pooled corpora, whereas each \sysname{} run builds a bounded graph from the question's 20 provided paragraphs, so we do not treat the published values as head-to-head. Within \sysname{}, moving from Qwen2.5-72B to \texttt{gpt-4o} provides $+7$~pp, while profile differences per tier are 1--2~pp; TPPR does not help MuSiQue at \texttt{gpt-4o} ($-2.5$~pp), its path chunks apparently redundant or noisy once the standard retrieval set suffices.

\begin{table}[htbp]
\caption{MuSiQue EM (200q) for \sysname{} retrieval profiles. Each run uses the question's 20 provided context paragraphs; published systems with different pooled corpora and readers are discussed in the text rather than treated as matched baselines.}
\label{tab:musique}
\centering
\small
\begin{tabular}{llr}
\toprule
\textbf{System} & \textbf{LLM} & \textbf{EM} \\
\midrule
\sysname{} \texttt{high\_recall}            & GPT-4o  & \textbf{32.5\%} \\
\sysname{} \texttt{path\_trust}             & GPT-4o  & 30.0\% \\
\sysname{} \texttt{trust\_filtered}         & Qwen 72B& 26.5\% \\
\sysname{} \texttt{high\_recall}            & Qwen 72B& 25.5\% \\
\bottomrule
\end{tabular}
\end{table}

Table~\ref{tab:wiki} shows \sysname{} results on 2WikiMultihopQA by question type. The \texttt{path\_trust} row with GPT-4o achieves 56.5\% overall EM. For context, HippoRAG reports 46.6\% EM and 59.5\% F1 with GPT-3.5-turbo-1106 on a pooled 6,119-passage corpus~\cite{gutierrez2024hipporag}; because \sysname{} instead uses a question-specific 20-paragraph graph, the values are not directly comparable. Within \sysname{}, the profile gain is localized to inference questions: \texttt{path\_trust} raises inference EM by $+13.7$~pp (31.8\%~$\to$~45.5\%) while leaving comparison (95.8\%) and compositional (28.9\%) EM unchanged. Inference questions require following a 2-hop chain (``who is the paternal grandfather of X?''), precisely the structure TPPR enumerates; the specificity of the gain supports, without proving, that TPPR provides targeted evidence rather than incidental overlap.

\begin{table}[htbp]
\caption{2WikiMultihopQA EM (200q) by question type. TPPR provides +13.7~pp on inference questions with GPT-4o while leaving other types unchanged. Comp. = comparison, Inf. = inference, Compos. = compositional, and 72B = Qwen2.5-72B-Instruct-4bit.}
\label{tab:wiki}
\centering
\small
\begin{tabular}{llrrrr}
\toprule
\textbf{Profile} & \textbf{LLM} & \textbf{EM} & \textbf{Comp.} & \textbf{Inf.} & \textbf{Compos.} \\
\midrule
\texttt{path\_trust}    & GPT-4o & \textbf{56.5\%} & 95.8\% & \textbf{45.5\%} & 28.9\% \\
\texttt{high\_recall}   & GPT-4o & 53.5\% & 95.8\% & 31.8\% & 28.9\% \\
\midrule
\texttt{path\_trust}    & 72B    & 44.0\% & 95.8\% & 22.7\% & 24.4\% \\
\texttt{high\_recall}   & 72B    & 42.5\% & 95.8\% & 22.7\% & 20.0\% \\
\bottomrule
\end{tabular}
\end{table}

\subsection{LLM--Retrieval Interaction}

For the profile-ablation task in Table~\ref{tab:eval-framework}, TPPR's utility varies with model capability and question type across three local model sizes (14B, 32B, 72B) and GPT-4o. On 2Wiki, the path\_trust benefit grows from 72B onward (+1.5~pp at 72B, +3~pp at GPT-4o overall; +13.7~pp on inference at GPT-4o). On MuSiQue, TPPR is neutral or slightly positive for local models but harmful at GPT-4o ($-2.5$~pp). These results are consistent with a dataset-dependent interaction: TPPR helps when explicit path evidence fills a gap in the retrieved context and hurts when additional path chunks add noise to already sufficient context. For knowledge-retention deployments using the tested local models, \texttt{path\_trust\_filtered} is the most conservative default because it is best or tied-best at all three local model sizes on the benchmark suite.

Replacing the Qwen2.5-14B extraction model with GPT-4o on MuSiQue (answer model fixed) left EM unchanged at 32.5\% on \texttt{high\_recall}: extraction quality is not the dominant bottleneck, and the 37.5\% retrieval failure rate more likely reflects how entity-hop traversal anchors and expands from query entities. Answer-model choice mattered more than ingest-model choice.

\subsection{Hallucination and Faithfulness}

For the missing-context task, we evaluate on HotpotQA distractor with a deliberately impoverished corpus: the two gold supporting articles are removed before ingestion, so only the eight distractor paragraphs enter the graph and the correct answer is definitively absent, making \sysname{}'s warning rule directly testable---the model must prefix any general-knowledge fallback with an explicit sentinel. Responses are classified as \emph{warned} (sentinel present), \emph{hallucinated} (no sentinel, EM=0), or \emph{correct} (no sentinel, EM=1). We evaluate $n=100$ questions with GPT-4o across the \texttt{high\_recall} and \texttt{trust\_filtered} profiles.

\begin{table}[htbp]
\caption{Hallucination rates on HotpotQA distractor-only corpus ($n=100$, GPT-4o). Gold supporting articles are withheld; \sysname{} must acknowledge the gap or hallucinate. Comp. = comparison and Ack. = explicit acknowledgment of missing context.}
\label{tab:hallucination}
\centering
\small
\begin{tabular}{lccc}
\toprule
\textbf{Profile} & \textbf{Halluc.} & \textbf{Ack.} & \textbf{Correct} \\
\midrule
\texttt{high\_recall}    & 21\% & 70\% & 9\% \\
\texttt{trust\_filtered} & 18\% & 74\% & 8\% \\
\midrule
\multicolumn{4}{l}{\textit{\shortstack[l]{By question type\\(trust\_filtered)}}} \\
\quad Comp.\ ($n=21$) & 14.3\% & 66.7\% & 19.0\% \\
\quad Bridge ($n=79$) & 19.0\% & 75.9\% & 5.1\% \\
\bottomrule
\end{tabular}
\end{table}

Table~\ref{tab:hallucination} shows trust filtering reduces hallucination by 3~pp overall ($21\% \to 18\%$) and 9.5~pp on comparison questions ($23.8\% \to 14.3\%$). The mechanism is interpretable: low-confidence distractor triples about related-but-wrong entities can give the model enough apparent signal to answer without flagging, and the 0.6 threshold removes some of them, leaving a sparser context that makes the gap visible. Bridge hallucination is less affected, plausibly driven more by parametric GPT-4o memory. The 70--74\% acknowledgment rate indicates the warning rule often functions as designed.

For the present-context faithfulness task, we evaluate on the QA portion of RAGTruth~\cite{niu2024ragtruth}, ingesting each example's context into a fresh temporary KG, running the \sysname{} pipeline, and classifying each response as faithful or unfaithful with a GPT-4o judge~\cite{zheng2023judging}. Because LLM judges show structured variability~\cite{ingram2025disagreement} and ours shares a model family with several answer runs, we treat this as an auxiliary signal. On the same 100 deduplicated examples (4 acknowledgments each, excluded per the metric), \texttt{high\_recall} is unfaithful on 20/96 (20.83\%) and \texttt{trust\_filtered} on 16/96 (16.67\%), a 4.16~pp reduction. The absent-context (HotpotQA distractor) and present-context (RAGTruth) settings thus show the same directional pattern: trust-weighted retrieval is associated with lower hallucination in both.

\section{Discussion}
\label{sec:discussion}

The results show the promise of inspectable, expert-scoped access while exposing limits in trust scoring, graph isolation, and the formative pilot; this section also examines the data foundation itself, whose design questions we regard as having the most lasting relevance to digital libraries.

\subsection{Knowledge Retention Benefits}

Using repository metadata, document structure, and stable citation URLs, the service turns passive archives into an expert-centered access layer with visible provenance.

The intended relationship echoes the enchanted portraits of former Hogwarts headmasters in the Harry Potter series: representations that advise from their subjects' accumulated knowledge while remaining distinct from the people themselves.\footnote{On the nature and limitations of wizarding portraits, see \url{https://harrypotter.fandom.com/wiki/Portrait}.} Their limitations are a feature of the medium, not a failure. Virtual experts follow the same contract: grounded in a specific collection, bounded by source documents, and inspectable.

\subsection{Author Attribution Scope}
\label{sec:attribution}

The pipeline scopes an expert's knowledge base to publications retrieved through the NTRS author parameter or supplied through curated local-folder ingest. Attribution is a practical scoping signal---present in repository metadata, auditable, requiring no elicitation---but a proxy, not ground truth, for whose knowledge a document contains: a signature may mark approval rather than authorship, a multi-author document mixes very different contributions, and operationally important manuals and procedures are often unsigned precisely because they are institutional common knowledge, so they are excluded or attributed only by an LLM guess.

The two collections, which exhibit both ingestion paths, make this concrete. The 27-document collection (\ifanonymous\else B.~Danette Allen\fi) entered through NTRS author search and carries repository type metadata: 13 peer-reviewed publications (12 conference papers, one accepted manuscript), 12 presentations or posters, and two others (a fact sheet and a white paper)---notably, no technical memoranda or formal reports. The 47-document collection (\ifanonymous\else Natalia Alexandrov\fi) entered through local-folder ingest of a corpus the represented expert curated and supplied herself, and carries no repository type metadata; several of its stored titles are metadata-inference artifacts (a conference template's ``Preparation of Papers'' heading captured as a title)---the silent-attribution risk above, observed in our own data. Her curation also reached beyond her authored record, including colleagues' publications she considered part of her working knowledge: expert-chosen scoping diverging from authorship exactly as the proxy critique predicts. Repository-mediated ingestion carries type evidence for free; local ingestion must reconstruct it, the practical argument for role-typed metadata.

Two design directions follow. An explicit \texttt{doc\_role} field (authored research, contributed chapter, approved material, institutional document) would let retrieval and trust scoring condition on how a document relates to the expert. And unattributed institutional knowledge needs its own entry path: local-folder ingest can hold an ``institutional'' collection mechanically, but such a collection is not an expert, and Section~\ref{sec:isolation} discusses how it should relate to per-expert stores.

\subsection{Isolation versus Interconnection}
\label{sec:isolation}

The central storage choice---separate graphs and indices per expert---prevents cross-expert contamination: retrieval for one expert can never silently draw on another's record. But the same boundary blocks the cross-expert synthesis real knowledge-seeking often requires: a worker may need the record of someone they never collaborated with, and materials produced by different experts are interrelated through shared programs, methods, and coauthored reports, which the current design duplicates across stores rather than linking. Isolation helps when the question is expert-scoped, when provenance must attach to one person's record, and when entity collisions across subfields threaten contamination; it hurts when the question is organizational, when the evidence chain crosses collections, and when duplicated coauthored material drifts out of sync.

To quantify how much organizational knowledge the boundary cuts through, we measured overlap between the two expert graphs. Of the 25,534 entities, 832 names appear in both graphs (13.4\% of the smaller graph's entities; Jaccard 0.034), 118 distinct $(subject, relation, object)$ triples are shared (2.3\% of the smaller graph's distinct triples), and two of the 74 documents are coauthored works present in both collections. For this expert pair the seam is thin: the collections occupy largely disjoint regions of the agency's record, with overlap concentrated in a small set of common entities rather than in shared evidence chains.

The overlap region is what a shared graph would represent once and the isolated design represents twice---and where cross-expert routing (Section~\ref{sec:futurework}) has evidence to build on. Isolation remains the right default for expert-scoped answering; interconnection belongs in an explicit, provenance-preserving layer above the stores, not in collapsing them.

\subsection{Formative Human Evaluation}
\label{sec:human_eval}

The masked workbench of Section~\ref{sec:workbench} implements the human-evaluation row of Table~\ref{tab:eval-framework} and was under active data collection at the reported snapshot. We report the pilot here, in the Discussion, as a \emph{formative, exploratory} study rather than a primary result: it checks directional viability and surfaces design issues, and supports no inferential claims. The sample is small ($n=10$, seven of whom knew the represented experts in person; most completed only part of the 10-question set), deployment artifacts partially confound the quality comparison, and we report no inferential statistics, since within-participant and across-question dependencies preclude significance testing at this size. The conservative reading of the identification task is the 61.5\% accuracy of evaluators with \emph{no} prior familiarity, not the 95.3\% of familiar colleagues; neither implies general users could detect expert-specific behavior at these rates. The planned full study will expand to at least 30 evaluators with no prior personal knowledge of the represented experts.

The analysis uses the 56 complete question-level blocks (of 61 submitted; 336 response ratings), each presenting six responses---\veA{}, \veB{}, OpenAI \texttt{gpt-4o}, Anthropic \claudemodel{}, Google \geminimodel{}, and a local \gptoss{} baseline---under randomized aliases (A--F). Participants rated each response for accuracy (1--5) and humanness (1--5), then identified which alias they believed was \veA{} (\ifanonymous\else B.~Danette Allen\fi) and which was \veB{} (\ifanonymous\else Natalia Alexandrov\fi ), with confidence (1--5). The task is forced-choice: there is no ``neither'' option, and participants may choose the same alias for both virtual experts if they believe it best fits both.

\subsubsection{Response Quality Ratings}

Table~\ref{tab:human_ratings} reports mean accuracy and humanness ratings by response source. Virtual experts rated higher on accuracy than every baseline system (3.89 vs.\ 3.31 pooled), though the difference is modest. The larger effect is on humanness: virtual experts score 3.58 on average versus 1.70 for baseline systems. Prior work shows LLM families exhibit detectable stylistic fingerprints~\cite{bitton2025detecting,mcgovern2024fingerprints}; the virtual experts' humanness distributions skew strongly toward 4--5 (61\%/59\% of \veA{}/\veB{} ratings in the top two positions, vs.\ 15\% for GPT-4o and 7\% for Claude).

The accuracy gap warrants caution: several baseline responses opened with AI self-identification that participants sometimes penalized, while virtual experts engaged in first person, so the comparison reflects deployment design rather than a controlled accuracy test.

\begin{table}[htbp]
\caption{Mean perceived accuracy and humanness ratings by response source (1--5 scale, $n=56$ ratings per source), from the formative pilot. Virtual experts receive higher humanness ratings while remaining competitive on accuracy; see the confound discussion in Section~\ref{sec:qualobs}.}
\label{tab:human_ratings}
\centering
\small
\renewcommand{\arraystretch}{1.1}
\begin{tabular}{@{}lrrrr@{}}
\toprule
\textbf{Source} & \multicolumn{2}{c}{\textbf{Accuracy}} & \multicolumn{2}{c}{\textbf{Humanness}} \\
               & Mean & SD & Mean & SD \\
\midrule
\veA{}     & 3.88 & 0.90 & 3.61 & 1.36 \\
\veB{}     & 3.89 & 0.85 & 3.55 & 1.32 \\
\midrule
GPT-4o     & 3.38 & 1.17 & 1.86 & 1.20 \\
\gptoss{}  & 3.32 & 1.16 & 1.77 & 1.03 \\
Gemini 2.5 & 3.29 & 1.34 & 1.77 & 1.16 \\
Claude 4.6 & 3.25 & 1.39 & 1.39 & 0.76 \\
\bottomrule
\end{tabular}
\end{table}

\subsubsection{Expert Identification Task}

Participants identified \veA{} correctly in 87.5\% of judgments and \veB{} in 87.5\%, with both correct in 85.7\% of cases ($n = 56$). Under random independent selection from six aliases, chance performance is 16.7\% per expert and 2.8\% for both simultaneously. Confidence was substantially higher when both identifications were correct (4.48 vs.\ 3.00), suggesting a real signal rather than guessing.

Per-participant rates and the familiarity split are reported in Tables~\ref{tab:human_ident} and~\ref{tab:human_familiarity}. The seven who had met or worked with both experts in person identified them at 95.3\% accuracy (mean confidence 4.51), while the three with no prior familiarity reached 61.5\%, still above chance but less confident (mean 3.46). The familiar-evaluator figure should be read as an upper bound specific to colleagues with a personal baseline for comparison; the unfamiliar-evaluator figure is the more conservative---though still underpowered---estimate of what expert-specific behavior is perceptible to users in general. The gap between them is consistent with distinctive domain knowledge and communication patterns being recoverable primarily by evaluators who know the experts.

\begin{table}[htbp]
\caption{Per-participant identification accuracy in the formative pilot ($n$ = complete question blocks). \veAshort{}/\veBshort{} = \veA{}/\veB{}; F = familiar with experts in person; U = unfamiliar; Conf. = mean confidence (1--5). Row order randomized.}
\label{tab:human_ident}
\centering
\small
\renewcommand{\arraystretch}{1.1}
\begin{tabular}{@{}lrrrrcc@{}}
\toprule
\textbf{Participant} & \textbf{\veAshort{}\%} & \textbf{\veBshort{}\%} & \textbf{Both\%} & \textbf{$n$} & \textbf{Conf.} & \textbf{Fam.} \\
\midrule
P01 &  67 &  67 &  67 & 3  & 3.7 & U \\
P02 &  90 &  90 &  90 & 10 & 4.6 & F \\
P03 & 100 &  80 &  80 & 5  & 3.8 & F \\
P04 &  80 & 100 &  80 & 5  & 5.0 & F \\
P05 &  40 &  40 &  40 & 5  & 2.8 & U \\
P06 &  80 &  80 &  80 & 5  & 4.0 & U \\
P07 & 100 & 100 & 100 & 3  & 5.0 & F \\
P08 & 100 & 100 & 100 & 5  & 4.0 & F \\
P09 & 100 & 100 & 100 & 5  & 4.8 & F \\
P10 & 100 & 100 & 100 & 10 & 4.5 & F \\
\midrule
Chance & 16.7 & 16.7 & 2.8 & -- & -- & -- \\
\bottomrule
\end{tabular}
\end{table}

\begin{table}[htbp]
\caption{Humanness ratings and identification accuracy split by prior familiarity with the real experts. VE = virtual experts; $n_r$ = raters; $n_j$ = complete question blocks, each containing two expert identifications. Conf. = mean confidence (1--5). The unfamiliar-evaluator row is the conservative estimate.}
\label{tab:human_familiarity}
\centering
\small
\renewcommand{\arraystretch}{1.1}
\begin{tabular}{@{}lrrrrrrr@{}}
\toprule
 & \multicolumn{2}{c}{\textbf{Humanness (VE)}} & \multicolumn{4}{c}{\textbf{Identification}} & \\
\cmidrule(lr){2-3}\cmidrule(lr){4-7}
\textbf{Group} & Mean & SD & \veAshort{}\% & \veBshort{}\% & Both\% & Conf. & $n_r$/$n_j$ \\
\midrule
Unfamiliar & 3.31 & 1.64 & 61.5 & 61.5 & 61.5 & 3.46 & 3 / 13 \\
Familiar   & 3.66 & 1.22 & 95.3 & 95.3 & 93.0 & 4.51 & 7 / 43 \\
\midrule
Overall    & 3.58 & 1.33 & 87.5 & 87.5 & 85.7 & 4.27 & 10 / 56 \\
\bottomrule
\end{tabular}
\end{table}

\subsubsection{Qualitative Observations}
\label{sec:qualobs}

Open-ended comments reveal three recurring themes: \emph{stylistic over-encoding}, where one virtual expert was often identified through cultural and stylistic cues participants felt were artificially concentrated---a persona-strength calibration problem rather than a retrieval failure; \emph{domain specificity as a positive signal}, with familiar participants recognizing distinct programs, characteristic phrasing, and a consistent intellectual posture, exactly the distinction expert isolation is designed to preserve; and \emph{response-source artifacts}, where baseline systems' AI self-identification let participants narrow the field, so we treat the humanness gap reported in Table~\ref{tab:human_ratings} as deployment-relevant but not fully controlled.

\subsection{Current Limitations}

Limitations include manual author aliases, isolated expert graphs, heuristic trust thresholds, and the formative status of the human pilot. The service can switch graphs but cannot compose cross-expert answers, and expert knowledge is not temporally scoped at query time: responses do not distinguish what the expert knew at a given date from the full record.

More broadly, the scope of the technical findings should be stated precisely. The benchmark results establish that the \sysname{} retrieval architecture performs well on standard multihop QA under bounded, per-question corpora; they do not yet establish that the resulting virtual experts \emph{faithfully represent} an individual's knowledge across broader collections, domains, or question styles. Faithful representation is a property of the expert-collection setting, not the benchmark setting, and the two expert collections and single organizational domain examined here are insufficient to generalize. Expanding the evaluation across additional experts, collections, and domains is a primary goal of the ongoing full evaluation.

\subsection{Future Work}
\label{sec:futurework}

Future work will complete the ten-question human evaluation with repeated-measures analysis, at least 30 unfamiliar evaluators, and broader expert coverage. On the retrieval side: evidence-weighted subgraph retrieval beyond TPPR; sensitivity characterization and calibration of the ingest-confidence and composite-trust weights into empirical support probabilities; and the accuracy--cost trade-off of enabled grounding. On the data side: role-typed document metadata (Section~\ref{sec:attribution}), provenance-preserving cross-expert routing (Section~\ref{sec:isolation}), and automatic author-alias disambiguation.

\FloatBarrier
\section{Ethics, Consent, and Data Rights}
\label{sec:ethics}

\paragraph{Human evaluation.}
Participants in the formative pilot were NASA colleagues invited directly by the research team; they took part voluntarily, were informed of the study's purpose, and responded under randomized aliases, reported only in aggregate or per anonymized participant ID. NASA's required human-research screening determined that the evaluation did not constitute human subjects research---participants assessed system outputs rather than being studied themselves---and therefore did not require Institutional Review Board approval.

\paragraph{The represented experts.}
Both represented experts consented to their virtual counterparts: one (\ifanonymous\else B.~Danette Allen\fi) is a co-author, and the other (\ifanonymous\else Natalia Alexandrov\fi) authorized the use of her name and published record. Both went further, reviewing and helping tune the persona descriptions and strengths that condition response style. The lifecycle operations of Section~\ref{sec:system-overview} give each expert a concrete inspection-and-control path: audit via the citation interface, correction via re-ingestion, suspension via reset, and removal via deletion.
End users are informed that they are interacting with an AI simulation rather than the person: the serving system prompt instructs each virtual expert to disclose that it is an AI and not the original individual.
In this deployment, persona-only experts are created only through the curator-controlled TUI and with the represented subject's authorization, and the mode has served persona calibration rather than end-user access: it was used to let the subjects themselves judge whether a persona reads as them, not to expose ungrounded personas as answering experts.

\paragraph{Intellectual property of ingested materials.}
NTRS ingestion retrieves full text only through the repository's public API, for records it itself distributes; the locally supplied corpus was curated and provided by the represented expert herself. NTRS content is heterogeneous in rights status---U.S.\ government works are public domain; contractor reports and republished papers may carry third-party rights---handled through NASA's existing controls: every NTRS record has passed NASA's export-control and public-release screening before publication, and the deployment itself is internal to NASA rather than public-facing. Derived artifacts (chunks, triples, embeddings) stay on institutional infrastructure within the same deployment boundary as the source cache, and the interface displays excerpts only as evidence spans linked back to NTRS records. The institutional governance conditioning the code release (Section~\ref{sec:conclusions}) applies equally to the collections and the simulations: experts are created only by authorized curators, with per-expert access control via \texttt{allowed\_users}.

\section{Conclusions}
\label{sec:conclusions}

Built on \sysname{}, the prototype turns digital-library records into scoped, auditable expert knowledge bases. Its core contribution is the data foundation---author-scoped ingestion, evidence-aligned graphs, and lifecycle management---with conversational access as one application. The two collections span 74 documents and 22,734 extracted relations with inspectable provenance.

With GPT-4o on bounded, question-specific corpora, \texttt{path\_trust} reaches 56.5\% EM on 2WikiMultihopQA, while \texttt{high\_recall} reaches 32.5\% on MuSiQue. TPPR improves 2Wiki inference accuracy by 13.7 percentage points over high-recall retrieval but reduces MuSiQue EM by 2.5 points. MuSiQue's 37.5\% retrieval failure rate identifies coverage as a remaining bottleneck. These findings establish dataset-dependent behavior of the retrieval architecture; they do not establish faithful representation of an individual's knowledge.

The ten-participant masked pilot remains exploratory and partly confounded by deployment design. Further evaluation must broaden expert and unfamiliar-user coverage, alongside improvements to retrieval coverage, trust calibration, and provenance-preserving access across expert collections.

\textit{Reproducibility:}
\ifanonymous
\else
Code release awaits institutional export-control and patent review; evaluation datasets are public and cited.
\fi

\ifanonymous
\else
\section*{Acknowledgments}
We thank the anonymous reviewers \cite{EckerJCDL} for their suggestions for improvements in clarity.
This work was supported in part by NASA Langley Research Center and collaborators who helped shape the ALICE-backed knowledge-retention effort.

\fi

\FloatBarrier
\bibliographystyle{plainnat}
\bibliography{references}
\end{document}